\documentclass[]{jkas} 

\def\year{2023} 
\def\volume{56} 
\def\issue{1} 
\def\beginpage{1} 
\def\received{August 15, 2026} 
\def\accepted{September 27, 2026} 
\def\published{---} 
\date{Received \received; Accepted \accepted; Published \published}

\usepackage{xcolor}

\title{%
Orbital harmonics and phase-dependent spectral blending in
the eccentric binary $\chi$ Draconis 
}

\author[1,2 $\star$]{Byeong-Cheol Lee}{0000-0002-2783-0755}
\author[3,4]{Gazinur Galazutdinov}{0000-0003-1188-6487}
\author[4]{Gennady Valyavin}{0000-0002-9835-0548}
\author[5]{Myeong-Gu Park}{0000-0003-1544-8556}
\author[6]{Beomdu Lim}{0000-0001-5797-9828}
\author[5]{Heon-Young Chang}{0000-0003-2015-2725}
\author[7,8]{Shenghong Gu}{0009-0004-3025-3444}
\author[1]{Jae-Rim Koo}{0000-0001-8969-0009}

\affil[1]{Korea Astronomy and Space Science Institute, 776, Daedeokdae-Ro, Youseong-Gu, Daejeon 34055, Korea}
\affil[2]{Korea University of Science and Technology, Gajeong-ro Yuseong-gu, Daejeon 34113, Korea}
\affil[3]{Federal State Budget Scientific Institution Crimean Astrophysical Observatory of Russian AS, Nauchny 298409, Crimea}
\affil[4]{Special Astrophysical Observatory of the Russian AS, Nizhnij Arkhyz 369167, Russia}
\affil[5]{Department of Astronomy and Atmospheric Sciences, Kyungpook National University, Daegu 41566, Korea}
\affil[6]{Department of Earth Science Education, Kongju National University, 56 Gongjudaehak-ro, Gongju-si, Chungcheongnam-do 32588, Korea}
\affil[7]{School of Astronomy and Space Sciences, University of Chinese Academy of Sciences, Beijing 100049, People’s Republic of China}
\affil[8]{Yunnan Observatories, Chinese Academy of Sciences, Kunming 650216, People’s Republic of China}

\def\corrauthor{%
Byeong-Cheol Lee, \email{bclee@kasi.re.kr}
}

\def\runningauthor{%
Lee et al.
}

\def\runningtitle{%
Orbital harmonics and phase-dependent spectral blending in
the eccentric binary $\chi$ Draconis
}

\def\keywords{%
binaries: spectroscopic --- stars: individual: $\chi$ Draconis --- techniques: radial velocities --- stars: activity --- line: profiles
}

\def\abstracttext{%
We present a long-term spectroscopic study of the eccentric
double-lined binary $\chi$~Draconis using high-resolution BOES and
NRES observations. Generalized Lomb--Scargle analyses of the radial
velocities reveal significant periodicities at 280.5, 140.2, 93.5,
and 70.8~d. The dominant signal corresponds to the known binary
orbit, while the shorter periods closely match
$P_{\rm bin}/2$, $P_{\rm bin}/3$, and $P_{\rm bin}/4$. These
shorter-period signals disappear below the 1\% false-alarm
probability threshold after subtraction of the complete eccentric
Keplerian model, indicating that they are orbital harmonics rather
than independent Keplerian signals. Similar periodicities recur
in the bisector velocity span, bisector velocity curvature,
line depth, equivalent width, and chromospheric diagnostics. The
common harmonic pattern is best explained by the combination of
the non-sinusoidal eccentric orbital motion and orbital-phase-dependent
blending of the primary and secondary spectra. We conclude that
periodicities in spectroscopic diagnostics of eccentric SB2 systems
should be interpreted only after accounting for the complete
eccentric binary orbit and phase-dependent spectral blending.
}

\begin{document}
\jkashead 


\section{Introduction\label{sec:intro}}
%

%
\begin{table*}[t!]
\begin{center}
\caption{Stellar parameters of $\chi$ Draconis system}\label{tab1}
\begin{tabular}{lccc}
\hline 
Parameter &   Adopted value &  Reference\\
\hline
\hline
Spectral type					& F7 V & \citet{2001AJ....121.2148G}\\
$\textit{$m_{v}$}$ (mag)		& 3.57    & \citet{2010SerAJ.180...71C}\\
$\textit{B -- V}$ (mag)			& 0.489 & \citet{1997yCat.1239....0E}\\
Age (Gyr)					 & $\sim$5    & \citet{2011AA...530A.138C} \\
$\pi$ (mas)				        & 124.11 $\pm$ 0.87  &  \citet{1997yCat.1239....0E} \\
$T_{\rm{eff}}$ (K)               & 6101 $\pm$ 25    & \citet{2022AA...663A...4S} \\
$\rm{[Fe/H]}$				    & $-$0.64 $\pm$ 0.04   & \citet{2022AA...663A...4S} \\
log $\it g$ (cgs)				&  4.29 $\pm$ 0.04   & \citet{2022AA...663A...4S} \\
$\textit{$M_{\star}$}$ ($M_{\odot}$) & 1.00 ± 0.01   & \citet{2023MNRAS.522..792M} \\ 
$\textit{$R_{\star}$}$ ($R_{\odot}$) & 1.20 ± 0.09   & \citet{2010AARv..18...67T} \\ 
$\textit{$L_{\star}$}$ ($L_{\odot}$) & 1.86 $\pm$ 0.18 & \citet{1987AJ.....93.1236T}  \\
P$_{\rm bin}$ (days)                        & 280.611713 ± 0.000043     & \citet{2023MNRAS.522..792M}  \\
\textit{e}                      &  0.422975 ± 0.000143  & \citet{2023MNRAS.522..792M}  \\
Inclination  (°)	            & 74.42 ± 0.58 & \citet{2010AJ....139.2308F}  \\
$v_{\rm{rot}}$ sin $i$ (km s$^{-1}$)  & 2.5 ± 0.4	 &  \citet{1984ApJ...281..719G} \\
$P_{\rm{rot}}$ / sin $i$ (days)		  & 23.39 ± 0.09 & \citet{2018MNRAS.473L..41L} \\
\hline
\end{tabular}
\end{center}
\end{table*}

High-precision radial-velocity (RV) measurements are widely
used to detect stellar and substellar companions. At the
precision achieved by modern spectrographs, however, apparent
RV variations can also arise from stellar activity, pulsations,
spectral-line-profile variability, and instrumental or
data-reduction systematics. Line-profile diagnostics, including
the bisector velocity span (BVS), bisector velocity curvature
(BVC), line depth, and equivalent width (EW), together with
chromospheric indicators such as the Ca\,II H and K and Balmer
lines, are therefore commonly employed to distinguish orbital
motion from intrinsic stellar variability
\citep{2001A&A...379..279Q,Gray2005,2011A&A...528A...4B,2011A&A...525A.140D}.

The interpretation of spectroscopic diagnostics is complicated in
double-lined spectroscopic binaries because the observed spectrum
contains contributions from both stellar components. As their
relative RV separation changes over the binary orbit, the component
lines overlap to different degrees, producing
orbital-phase-dependent line blending. This effect can modify the
apparent line profiles, depths, and EWs of composite features even
when the intrinsic component spectra remain unchanged. Measurements
performed over fixed wavelength intervals are particularly
susceptible because Doppler-shifted features may enter or leave the
adopted bandpasses. Spectral disentangling can help isolate the
individual component spectra and thereby assess the influence of
line blending on the measured spectroscopic quantities
\citep{Simon1994,Hadrava1995,2009A&A...496..577Z}.

The nearby binary $\chi$~Draconis is a
double-lined spectroscopic binary (SB2) consisting of an
F7~V primary and a cooler late-G/early-K main-sequence
secondary. It has an eccentric
orbit with
$P_{\rm bin}=280.611713\pm0.000043$~d and
$e=0.422975\pm0.000143$
\citep{2023MNRAS.522..792M}. The system is particularly
well suited for investigating the relation between orbital
motion and spectroscopic variability because both stellar
components are directly detectable and their RV separation
changes substantially over the orbital cycle.
\citet{2018MNRAS.473L..41L} reported residual RV
variability, including a signal near 12~d, and discussed
magnetic activity, pulsations, and a short-period planetary
companion as possible origins. Subsequent spectropolarimetric
observations detected a weak, predominantly poloidal magnetic
field on $\chi$~Dra~A and provided an improved double-lined
orbital solution \citep{2023MNRAS.522..792M}.

The aim of this study is to determine whether the additional
periodicities detected in $\chi$ Dra arise from intrinsic stellar
variability, additional companions, or orbital effects associated
with the eccentric SB2 system.
We determine whether periodicities
remaining after sinusoidal pre-whitening represent independent
signals or the harmonic structure of the eccentric binary
orbit. We compare the RV periodograms with the
spectral-window function and with periodicities detected in
the BVS, BVC, line depths, EWs, chromospheric indicators, and
available photometric data. Finally, we assess to determine
whether the shorter-period signals arise from intrinsic stellar
variability or additional companions, or instead from the
combined effects of eccentric orbital motion and
orbital-phase-dependent spectral blending.

This paper is organized as follows. Section~2 describes the
observations and data reduction, Section~3 summarizes the stellar
and orbital properties of the system, and Sections~4 and 5 present
the RV analysis and the diagnostic tests, respectively. Section~6
discusses the origin of the detected periodicities and summarizes
the principal conclusions. 
The complete RV measurements are provided in Appendix~A.

\section{Observations and data reduction} \label{sec:style}
\subsection{BOAO/BOES}
The primary observations were obtained with the Bohyunsan Observatory Echelle
Spectrograph (BOES) mounted on the 1.8\,m telescope at Bohyunsan Optical
Astronomy Observatory (BOAO), Korea \citep{2007PASP..119.1052K}. 
An 80\,$\mu$m fiber provided a spectral resolving power of $R\approx90\,000$, and typical
signal-to-noise ratios (SNRs) of 150--200 were achieved in the
I$_2$ region with exposure times of 120--180\,s.

The spectra were reduced using standard IRAF procedures, and
precise RVs were derived with the RVI2CELL package
\citep{2007PKAS...22...75H}. The long-term stability of the
BOES RV system was monitored through regular observations of
the RV standard star $\tau$ Ceti, yielding an rms scatter of
approximately 7.5\,m\,s$^{-1}$
\citep{2013A&A...549A...2L}. The BOES RV measurements are listed in
Appendix~A (Table \ref{tab3}).

\subsection{LCO/NRES}
Additional high-resolution spectra were obtained with
the Network of Robotic Echelle
Spectrographs (NRES). \citep{2018SPIE10702E..6CS} operated by the Las Cumbres
Observatory (LCO; \citealt{2013PASP..125.1031B}).
NRES provides a resolving power of
$R\approx53\,000$ over the wavelength range
3800--8600\,\AA.
Observations were carried out with the McDonald Observatory
(USA) and Wise Observatory (Israel) units, yielding 26 and
17 spectra, respectively. Typical exposure times were
180\,s, providing SNRs  of $\sim$100--300 depending on observing conditions.

The archived spectra were reduced with the BANZAI--NRES
pipeline \citep{2018SPIE10707E..0KM}. RVs were
derived from the average of normalized cross-correlation
functions (CCFs; \citealt{2002A&A...388..632P}) computed over
38 spectral orders. The mean RV uncertainty of the NRES
measurements is approximately 65\,m\,s$^{-1}$ for
$\chi$~Dra. The NRES RV measurements are listed in
Appendix~A (Table \ref{tab4}).

\section{Stellar Characteristics\label{sec:star}}
We adopted the fundamental and orbital parameters of the
$\chi$~Draconis system primarily from \citet{2023MNRAS.522..792M},
supplemented by the interferometric orbit of
\citet{2010AJ....139.2308F} and the earlier combined
spectroscopic--visual solution of \citet{1987AJ.....93.1236T}.
The system has a combined apparent magnitude of
$V=3.57$~mag and its primary component, $\chi$~Dra~A,
is classified as an F7~V star
\citep{2001AJ....121.2148G}.
The adopted parameters of the primary are
$T_{\rm eff}=6101\pm25$~K \citep{2022AA...663A...4S},
$M_{\rm A}=1.00\pm0.01\,M_{\odot}$ \citet{2023MNRAS.522..792M} and
$R_{\rm A}=1.20\pm0.09\,R_{\odot}$
\citep{2010AARv..18...67T}.
A luminosity of approximately $1.86\,L_{\odot}$ has also
been reported for the primary \citep{1987AJ.....93.1236T}.

The secondary component, $\chi$~Dra~B, is a cooler,
convective main-sequence star. Its spectral type has generally
been constrained to the late-G/early-K range and is commonly
approximated as K0--K1~V
\citep{1987AJ.....93.1236T,2023MNRAS.522..792M}.
Earlier estimates give
$T_{\rm eff,B}\simeq4940\pm200$~K,
$M_{\rm B}=0.75\pm0.02\,M_{\odot}$, and
$L_{\rm B}=0.29\pm0.08\,L_{\odot}$
\citep{1987AJ.....93.1236T}.
Using the updated double-lined spectroscopic orbit and the
inclination measured by \citet{2010AJ....139.2308F},
\citet{2023MNRAS.522..792M} obtained dynamical masses of
$M_{\rm A}=1.00\pm0.01\,M_{\odot}$ and
$M_{\rm B}=0.71\pm0.01\,M_{\odot}$, corresponding to a
mass ratio of $q=M_{\rm B}/M_{\rm A}\simeq0.71$.

The interferometric orbit has an angular semimajor axis of
$0.1244\pm0.0011$~arcsec and an inclination of
$i=74.42\pm0.58^{\circ}$ \citep{2010AJ....139.2308F}.
The updated spectroscopic solution yields an orbital period of
$P=280.611713\pm0.000043$~d and an eccentricity of
$e=0.422975\pm0.000143$ \citep{2023MNRAS.522..792M}.
The projected semimajor axis of the relative orbit is
$a\sin i=0.9655$~au. Applying the interferometric inclination
gives
\begin{equation}
a=\frac{a\sin i}{\sin i}\simeq1.002~{\rm au},
\end{equation}
indicating that the physical semimajor axis of the relative orbit
is approximately $1$~au. Because the orbit is eccentric, this
quantity represents the semimajor axis and not a constant
instantaneous separation between the two components.
The stellar parameters are summarized in Table~\ref{tab1}.

\section{Radial Velocity Analysis and Orbital Solution}
%
\begin{figure}[!t]
\centering
\includegraphics[width=8.5cm]{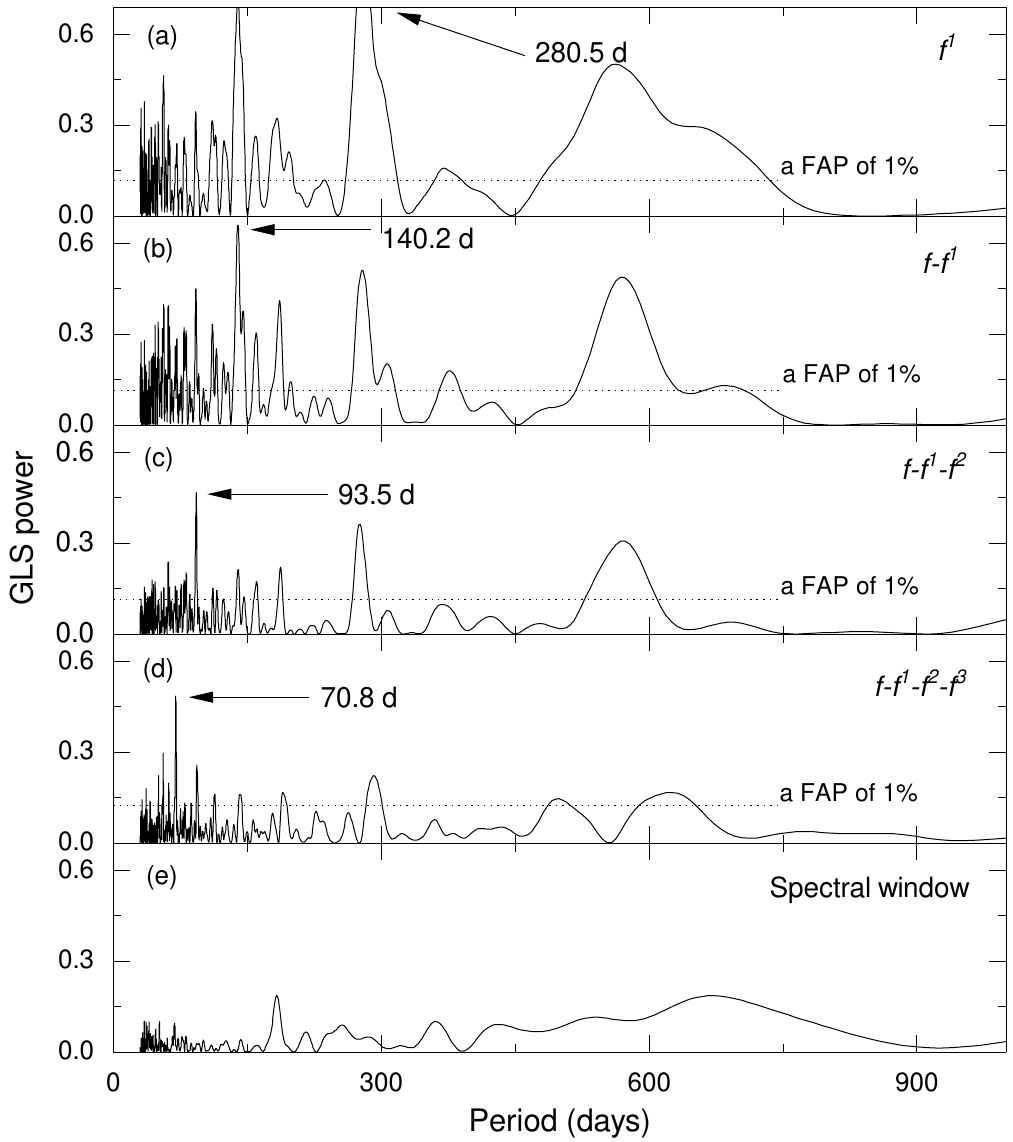}
\caption{GLS periodograms of the $\chi$~Dra RV
measurements. Panel (a) shows the periodogram of the original RVs.
Panels (b)--(d) show the periodograms after sequential subtraction
of sinusoidal components at 280.5, 140.2, and 93.5~d, respectively.
Panel (e) shows the spectral-window function. The horizontal dashed
lines indicate the 1\% FAP level. 
\label{f1}}
\end{figure}

\begin{table}
\renewcommand{\thetable}{\arabic{table}}
\centering
\caption{Orbital solutions by the MCMC fitting for  $\chi$ Draconis.} \label{tab2}
\begin{tabular}{lc}
\hline
\hline
parameter	& Value     \\
\hline
P (days)			& 280.5270	$^{+0.0044}_{-0.0043}$ \\
K (m s$^{-1}$)		& 17299.3674 $^{+0.4716}_{-0.5560}$ \\
$e$					& 0.4241 $^{+0.0003}_{-0.0005}$    \\
$\omega$ (deg)		& 117.7299 $^{+0.0569}_{-0.0517}$ \\\
MA$_b$ (deg)		& 40.8683 $^{+0.0449}_{-0.0459}$\\\
$N_{obs}$                    &  191 \\
\hline
\end{tabular}
\end{table}

\begin{figure*}[!t]
\centering
\includegraphics[width=15cm]{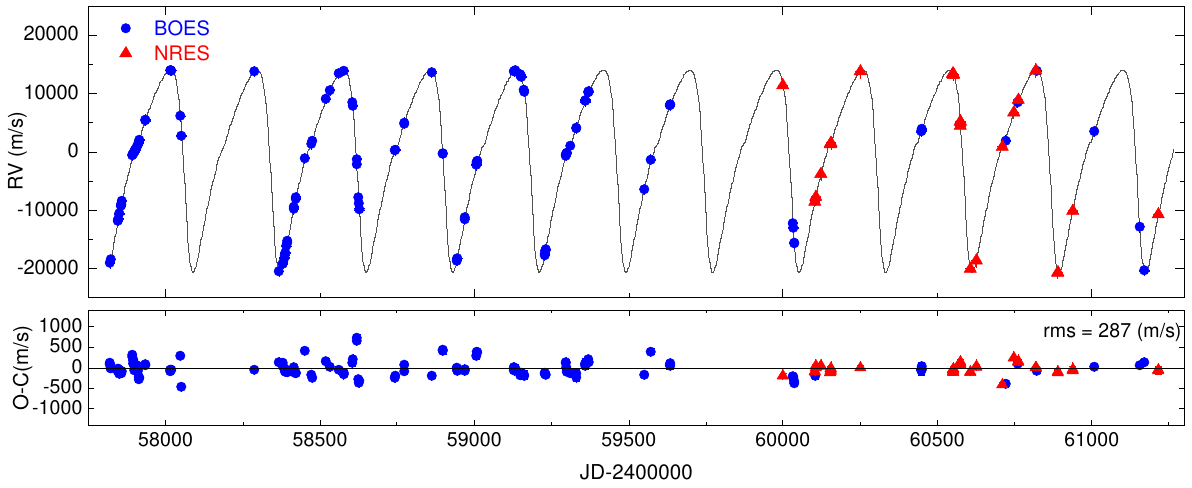}
\caption{RV measurements and best-fitting Keplerian model for
$\chi$ Dra. The upper panel shows the BOES and NRES measurements,
with the solid curve representing the best-fitting model with an orbital period of approximately 280.5~d.  The lower panel shows the post-fit RV residuals.}
\label{f2}
\end{figure*}

\begin{figure*}[!t]
\centering
   \includegraphics[width=11cm]{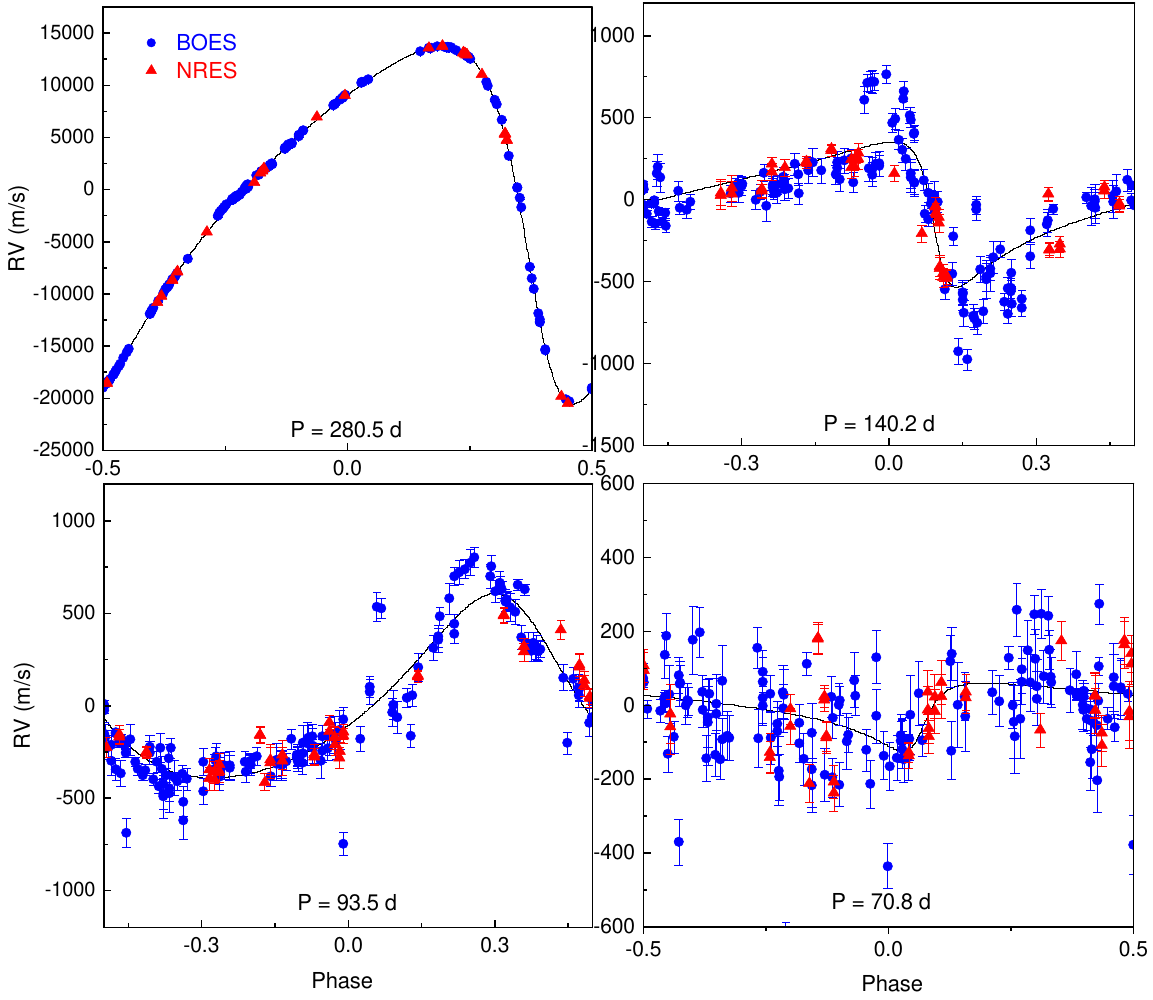}
\caption{Phase-folded RV measurements of $\chi$~Dra at
280.5, 140.2, 93.5, and 70.8~d. The upper-left panel shows the
best-fitting eccentric Keplerian binary model. The remaining
panels show the successive sinusoidal pre-whitening phase-folded
to the corresponding harmonic periods, with solid curves
representing sinusoidal fits for visualization. \label{f3}}
\end{figure*}
%

%
We calculated the generalized Lomb--Scargle (GLS; \citealp{2009A&A...496..577Z})
periodogram of the combined BOES and NRES RV measurements of $\chi$~Dra. 
The GLS method accounts for a
floating mean, measurement uncertainties, and uneven temporal
sampling. Possible sampling-induced periodicities were examined
separately using the spectral-window function shown in
Figure~\ref{f1}.

The dominant peak in the RV periodogram occurs near 280.5~d and
corresponds to the known binary orbital period. Successive
pre-whitening by sinusoidal components reveals additional peaks near
140.2, 93.5, and 70.8~d, respectively.
However, this procedure does not establish that these peaks represent
independent periodic signals. This is because an eccentric Keplerian RV curve is
intrinsically non-sinusoidal and therefore contains power at integer
multiples of the orbital frequency.

To distinguish these Keplerian harmonics from additional RV
variability, we fitted the combined RV data with an eccentric
Keplerian model using Exo-Striker \citep{2019ascl.soft06004T}.
The orbital parameters and their uncertainties were estimated using
a Markov chain Monte Carlo (MCMC) analysis. After subtraction of the
best-fitting Keplerian model, the peaks near 140.2, 93.5, and 70.8~d
fall below the 1\% false-alarm probability (FAP) threshold. The FAP
levels were estimated using a bootstrap randomization procedure
\citep{2003A&A...403.1077K}. This result supports the interpretation that these 
periodicities are predominantly harmonics of the eccentric binary orbit rather
than independent RV signals.

Figure~\ref{f2} shows the combined RV measurements and
the best-fitting 280.5-d eccentric Keplerian model and
Figure~\ref{f3} presents the RV measurements phase-folded to the
280.5, 140.2, 93.5, and 70.8-d periods.
Orbital solutions by the MCMC simulation for $\chi$ Draconis are summarized in Table~\ref{tab2}.

%
\section{Origin of the RV variations in the \texorpdfstring{$\chi$}{chi}~Draconis system}
Long-period RV variations in eccentric SB2 systems may arise
from intrinsic stellar variability, additional companions, or
orbital effects associated with the eccentric binary orbit.
The following analyses evaluate these possibilities using
spectroscopic, photometric, and RV diagnostics.

\begin{figure}
\centering
\includegraphics[width=8cm]{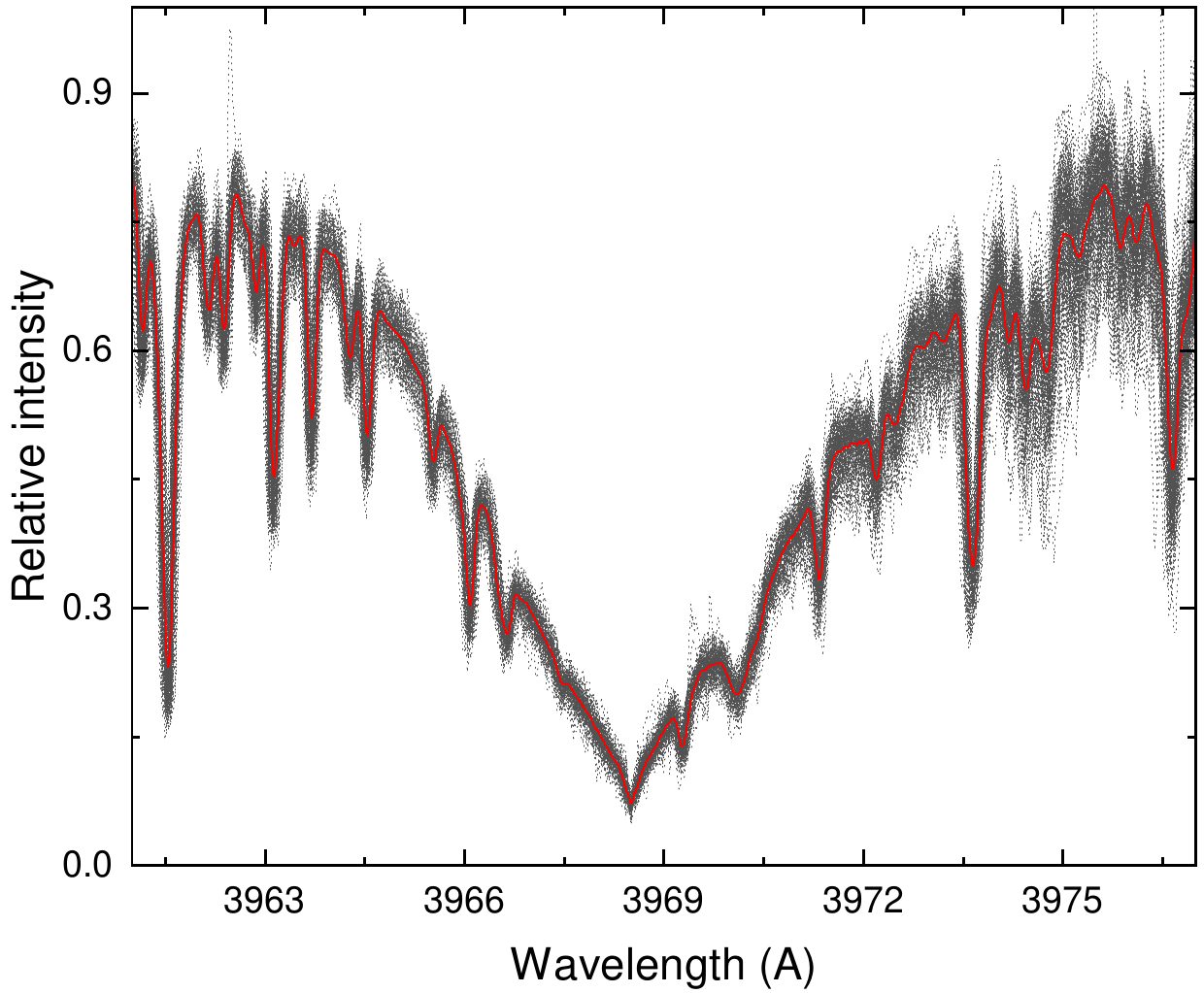}
\caption{Ca II H spectral region for $\chi$ Dra. The dotted lines are individual
spectra and the red solid line is the mean spectrum.
\label{f4}}
\end{figure}

\begin{figure}[!t]
\centering
\includegraphics[width=8cm]{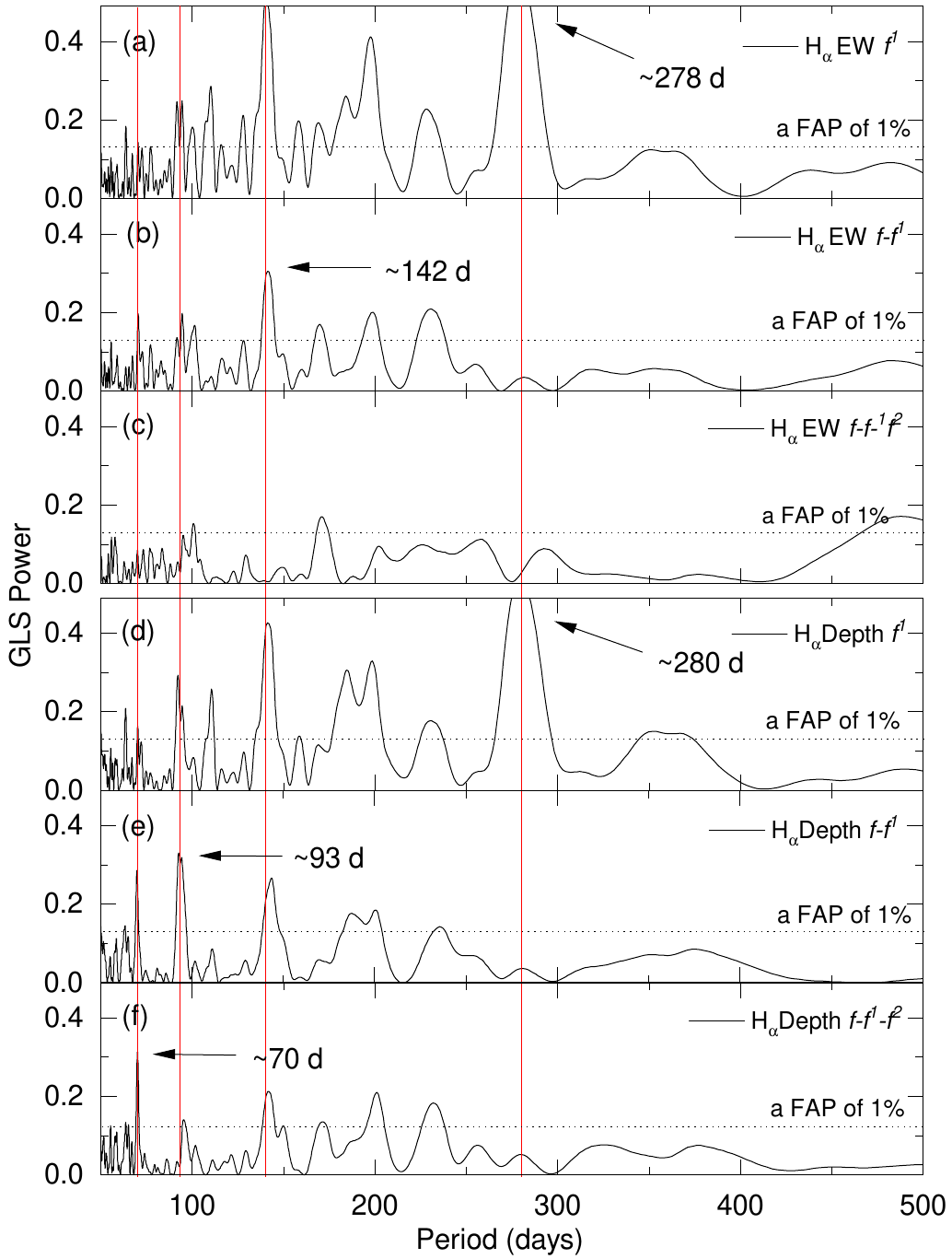}
\caption{GLS periodograms of the H$_{\alpha}$ activity diagnostics
for $\chi$~Dra. Panels (a)--(c) show the successive periodograms
of the EW measurements, and panels (d)--(f) show those of the line
depths. The labels $f_1$, $f-f_1$, and $f-f_1-f_2$ denote the
original and successively pre-whitened data sets. 
The horizontal dashed line in each panel denotes the 1\% FAP level. The vertical red lines mark periods of 70.8, 93.5, 140.2,
and 280.5~d.}
\label{f5}
\end{figure}

\begin{figure}[!t]
\centering
\includegraphics[width=8cm]{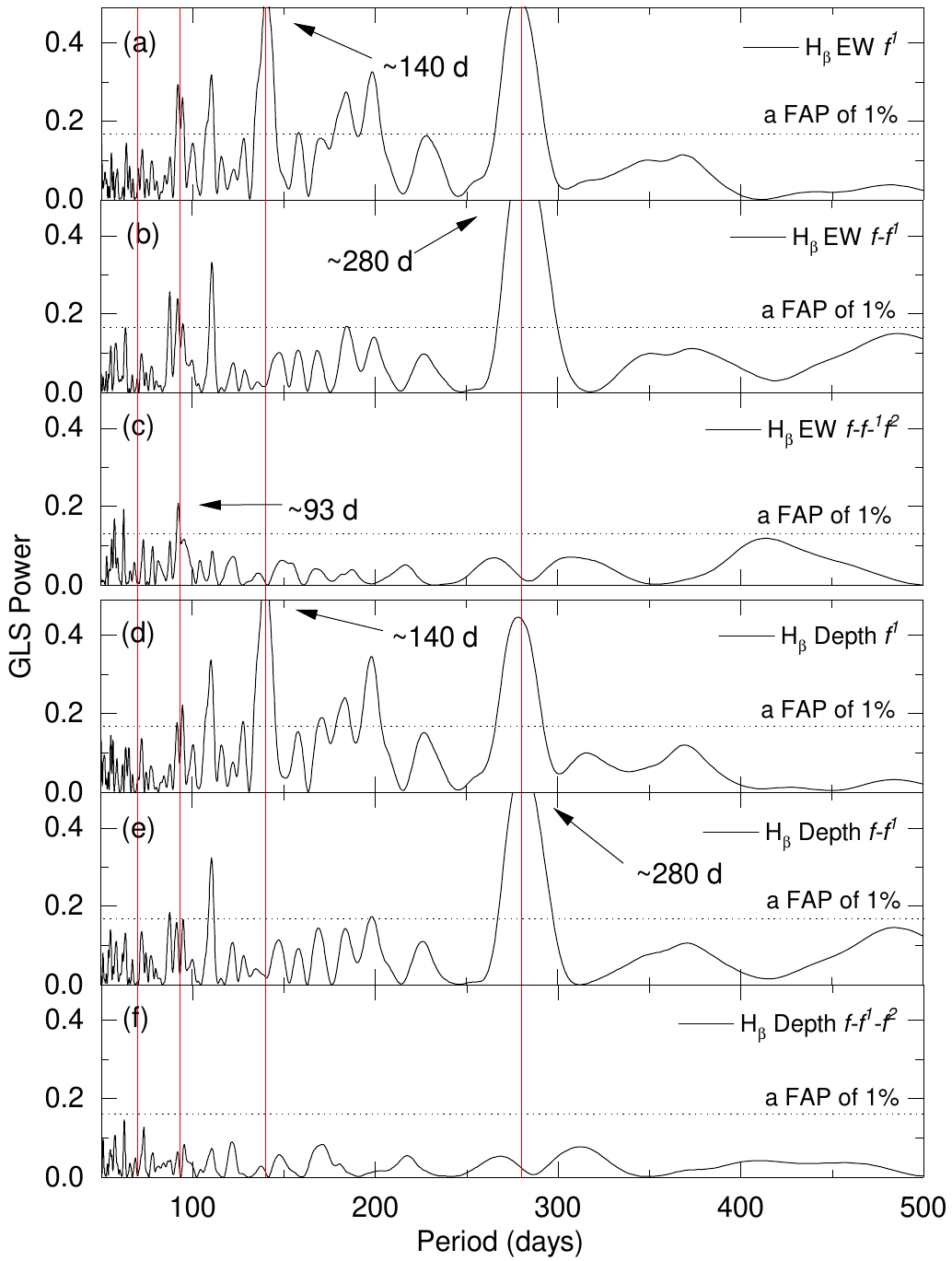}
\caption{GLS periodograms of the H$_{\beta}$ activity diagnostics
for $\chi$~Dra. Panels (a)--(c) show the successive periodograms
of the EW measurements, and panels (d)--(f) show those of the line
depths. The labels $f_1$, $f-f_1$, and $f-f_1-f_2$ denote the
original and successively pre-whitened data sets. 
The horizontal dashed line in each panel denotes the 1\% FAP level. The vertical red lines mark periods of 70.8, 93.5, 140.2,
and 280.5~d.}
\label{f6}
\end{figure}

\subsection{Chromospheric activity diagnostics}

The emission cores of the Ca\,II H (3968.492\,\AA) and
K (3933.682\,\AA) lines have long been recognized as
classical diagnostics of stellar chromospheric magnetic activity.
The most widely used quantitative measure is the Mount Wilson
$S$-index, which provides a standardized indicator of chromospheric
emission. \citet{Pace2013}, \citet{Seach2020}, and
\citet{2023MNRAS.522..792M} reported consistently low $S$-index values
for $\chi$~Dra, indicating a low level of chromospheric magnetic
activity. Furthermore, GLS analyses of
these activity measurements did not reveal any statistically
significant periodicities. These results indicate that the available
Ca\,II H and K activity diagnostics provide no evidence for persistent
or long-period chromospheric magnetic activity in the system.

We used the Ca\,II H line because its spectral region has a higher
signal-to-noise ratio than that of the Ca\,II K line in the BOES spectra.
Of the 148 available spectra, 140 with sufficiently high
signal-to-noise ratios and reliable continuum normalization were
selected for the comparison. Figure~\ref{f4} shows individual features in the Ca II H line region, and the red line is the mean spectrum. There is no prominent emission in the central regions.

The Balmer lines (H$_{\alpha}$ and H$_{\beta}$) and sodium lines are also frequently used as chromospheric activity indicators because they are sensitive to stellar atmospheric activity. These activity diagnostics can have a decisive effect on RV fluctuations.
The Na\,D lines were excluded from the analysis because they fall within the wavelength region contaminated by iodine absorption from the iodine cell.

Figures~\ref{f5} and \ref{f6} present the GLS periodograms of the EWs 
and line depths of the H$_\alpha$ and H$_\beta$ lines, respectively. Both chromospheric
diagnostics exhibit recurrent power near the dominant RV period
($\sim$280\,d) and its harmonic components at approximately 140, 93,
and 70\,d. Although these peaks are not consistently significant in
every diagnostic or after successive pre-whitening, the same set of
periodicities appears repeatedly in both the H$_\alpha$ and H$_\beta$
measurements. The close correspondence between these periods and the
orbital period, together with its integer harmonics, suggests that the
observed variability is more naturally explained by the binary orbital
motion and orbital-phase-dependent line-profile variations than by
independent chromospheric magnetic activity.

The detection of periodicities in the H-line diagnostics near those
found in the RV measurements initially suggests chromospheric
activity as a possible origin. However, the Ca\,II H profile shows
no detectable core emission or central reversal, and previous
measurements indicate a low level of chromospheric activity
\citep{Pace2013,Seach2020,2023MNRAS.522..792M}. These results
provide no evidence for strong chromospheric activity capable of
accounting for the complete RV variability. Nevertheless, a
low-amplitude activity contribution cannot be excluded solely from
the absence of Ca\,II H core emission.

The recurrence of periods close to $P_{\rm bin}/n$ in the H-line
diagnostics is therefore more consistent with binary orbital effects
and phase-dependent line profile contamination than with several
independent chromospheric cycles.

\subsection{Rotational modulation}
%

\begin{figure}[t]
\centering
   \includegraphics[width=8cm]{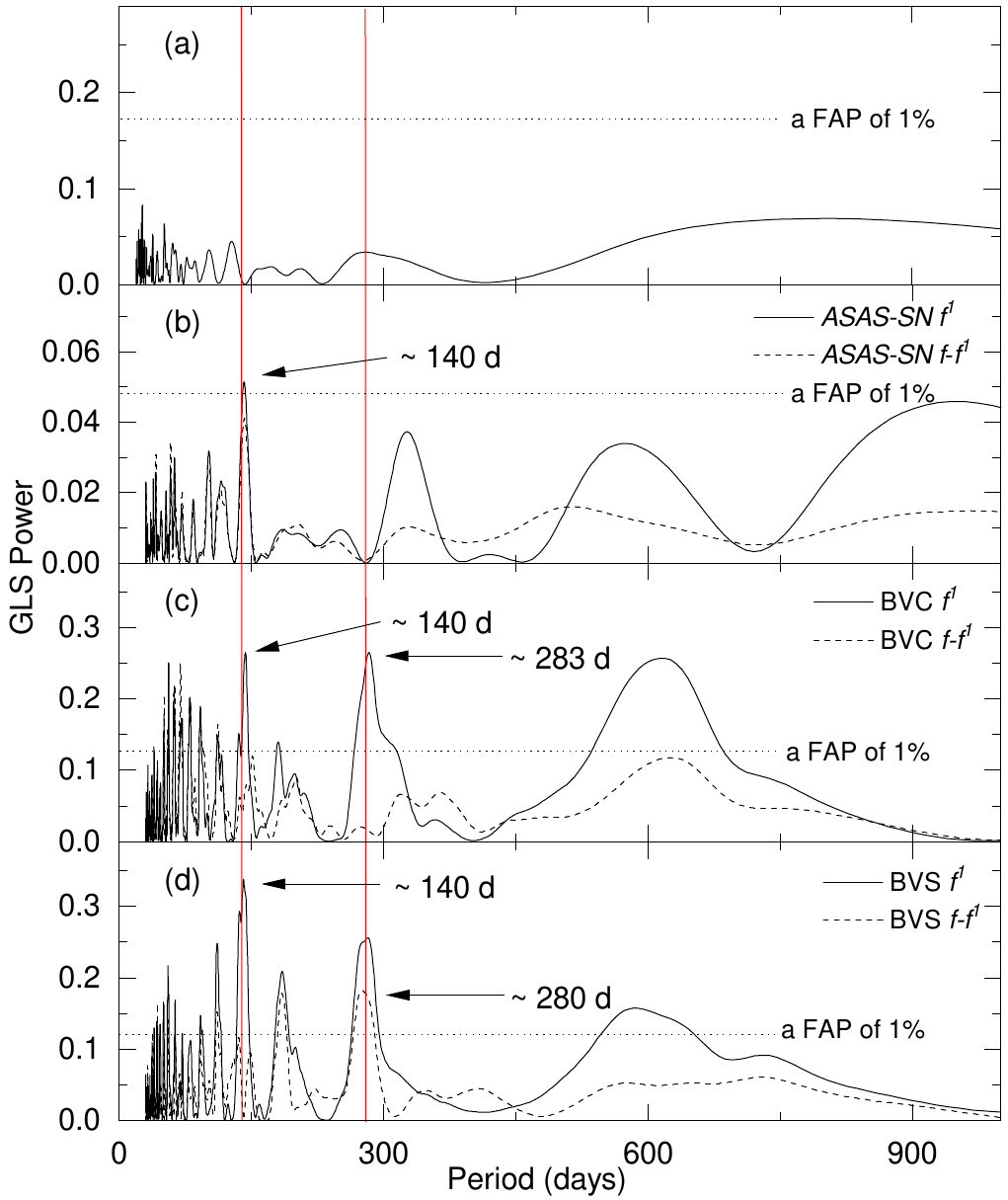}
   \caption{GLS periodograms of the photometric and
line-bisector measurements of $\chi$~Dra: (a) \textit{HIPPARCOS}
photometry, (b) ASAS-SN photometry, (c) BVC, and (d) BVS.
The vertical red lines mark periods of
140.2, and 280.5 d. The horizontal dashed lines indicate
the 1\% FAP level.\label{f7}}
\end{figure}

   \begin{figure*}[!t]
   \centering
   \includegraphics[width=15cm]{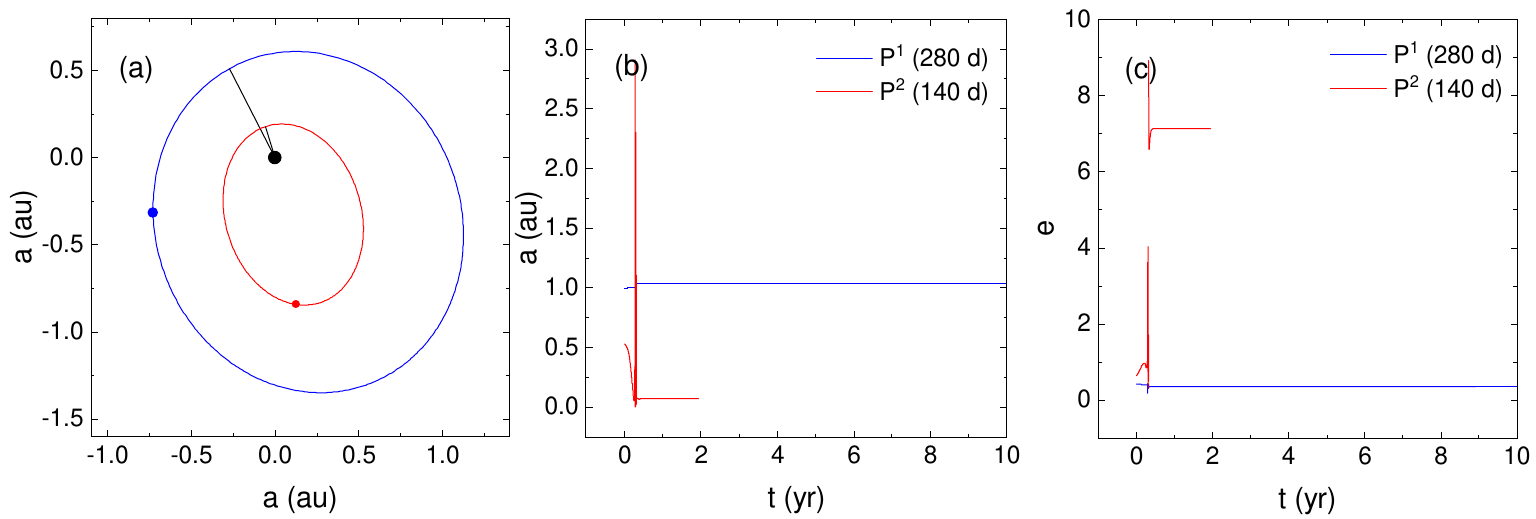}  
      \caption{Example orbital evolution of the binary-plus-planet
configuration consisting of $\chi$~Dra A, $\chi$ Dra B, and a
putative 140-d planet. Panel (a) shows the trajectories in the
orbital plane, while panels (b) and (c) show the evolution of the
semimajor axes and eccentricities, respectively. The integration
becomes unstable after approximately two years, when the
putative planetary orbit configuration becomes unstable.}
         \label{f8}
   \end{figure*}
%

To search for brightness variations associated with stellar rotational origin of the observed RV variations, we analyzed photometric data obtained from \textit{HIPPARCOS} and ASAS-SN, together with bisector velocity measurements (BVS and BVC).

The \textit{HIPPARCOS} photometric data consist of 114 measurements
obtained between JD\,2447867.53946 and JD\,2449049.98752, covering a
time span of 1182\,days. The observations exhibit a photometric
scatter of approximately 0.014\,mag.
Figure~\ref{f7}(a) shows no significant peak in the GLS periodogram.

A total of 366 ASAS-SN photometric measurements obtained between
JD\,2456741.053 and JD\,2458432.701, covering a time span of
1692\,days, were analyzed. The GLS periodogram
(Figure~\ref{f7}(b)) exhibits a significant peak near 140\,days,
which coincides with approximately one-half of the binary orbital
period. A broad distribution of power is also present at longer
periods, however no additional well-defined statistically significant
periodicity is detected.

Stellar rotational modulation by surface inhomogeneities can produce
asymmetries in spectral line profiles and induce apparent RV
variations \citep{2001A&A...379..279Q}. To investigate possible
line-profile variations, we analyzed the relatively isolated V\,I 6230.798\,\AA\,  line,
which lies outside the iodine absorption region. Although this
feature is not strongly affected by nearby atomic lines or iodine
absorption, its profile may still be influenced by the
Doppler-shifted spectrum of the secondary component. Two
bisector quantities were calculated at the 40\% and 80\% flux levels:
the BVS ($=V_{\rm top}-V_{\rm bottom}$) and the
BVC ($=[V_{\rm top}-V_{\rm center}] -[V_{\rm center}-V_{\rm bottom}]$).

The GLS periodograms of the BVC and BVS measurements are shown in
Figures~\ref{f7}(c) and (d). Both bisector diagnostics exhibit
significant peaks near $\sim$140 and $\sim$280\,days,
respectively. Although weaker residual peaks remain after
pre-whitening, no additional statistically significant periodicity is
identified. 

The recurrence of similar periods in the photometric and bisector
measurements could at first glance suggest rotational modulation.
However, these periods cluster near the binary orbital period and
its integer harmonics rather than near the estimated stellar
rotation period of approximately 23~d. The available diagnostics
therefore do not support stellar rotation as the primary origin
of the observed RV periodicities.

\subsection{Testing the planetary companion interpretation}
Planet occurrence around single stars is now known to be common
\citep{2013PNAS..11019273P}, while approximately half of solar-type
stars are members of binary or multiple systems
\citep{1991A&A...248..485D}. Consequently, a substantial fraction of
planetary systems is expected to form and evolve in multiple-star
environments. Observations of circumstellar and circumbinary disks
support this expectation, demonstrating that planet formation can
proceed in binary systems
\citep{2007ApJ...658.1289T}. Nevertheless,
detecting and characterizing planets in close binaries remain
challenging because binary orbital motion, spectral-line blending,
and dynamical interactions complicate both the measurements and their
interpretation.

\citet{2018MNRAS.473L..41L} reported an approximately 12-d periodicity
in the RV residuals of $\chi$~Dra~A and discussed a short-period
planetary companion as one of its possible origins. However, this
periodicity is not recovered with comparable significance in our
extended data set. We therefore examined whether the strongest
additional signal detected in the present analysis, at approximately
140~d, could instead be attributed to a planetary companion.

A proposed orbital configuration must also satisfy
basic dynamical-stability constraints. We therefore performed
numerical orbital integrations to test the binary-plus-planet
hypothesis and to examine the dynamical evolution of the proposed
configuration. The integrations were carried out using a customized
implementation of the SYMBA symplectic $N$-body algorithm
\citep{1998AJ....116.2067D} incorporated into the
\texttt{Exo-Striker} framework \citep{2019ascl.soft06004T}.
The orbital elements obtained from the posterior analysis were
converted to Jacobi coordinates and used as the initial conditions
for the integrations. 

As shown in Figure~\ref{f8}, although the 10-yr integration baseline does not establish
general stability limits, it provides no support for the
planetary interpretation of the 140-d signal. 
This experiment is intended only as a consistency check for
the representative best-fitting configuration; it does not
provide a general stability map or exclude all possible
planetary orbits near this period.

\section{Discussion}\label{sec:discussion}
The analyses presented above indicate that orbital effects
associated with the eccentric binary orbit provide the most
plausible explanation for the additional periodicities detected
in $\chi$~Dra. Below, we discuss how the observed harmonic
structure and the behavior of multiple spectroscopic diagnostics
support this interpretation and its implications for eccentric
SB2 systems.

The RV periodogram is dominated by the known binary orbital
period of 280.5~d. Successive sinusoidal pre-whitening
reveals additional peaks at 140.2, 93.5, and 70.8~d,
corresponding closely to $P_{\rm bin}/2$,
$P_{\rm bin}/3$, and $P_{\rm bin}/4$, respectively. No
corresponding peaks are present in the spectral-window
function, indicating that these periodicities are unlikely to
result from temporal sampling.

For an eccentric Keplerian orbit, the stellar RV is

\begin{equation}
V_r(t)=
\gamma+
K\left[
\cos\left(\nu(t)+\omega\right)
+
e\cos\omega
\right],
\label{eq:rv}
\end{equation}

where $\gamma$ is the systemic velocity, $K$ is the RV
semi-amplitude, $\nu(t)$ is the true anomaly, $\omega$ is
the argument of periastron, and $e$ is the orbital
eccentricity \citep{MurrayDermott1999,Hilditch2001}.

Because the true anomaly evolves nonlinearly with time, the
RV curve is non-sinusoidal and may be expressed as a Fourier
series,

\begin{equation}
V_r(t)=
\gamma+
\sum_{n=1}^{\infty}
A_n
\cos\left[
\frac{2\pi n}{P_{\rm bin}}
(t-T_{\rm ref})+\phi_n
\right],
\label{eq:fourier}
\end{equation}

where $n=1$ represents the orbital frequency and $n>1$
its harmonic components \citep{Smart1977}. Consequently,
eccentric orbital motion produces power at integer
multiples of the orbital frequency, giving rise to peaks near
$P_{\rm bin}/n$.

To quantify the expected harmonic content, we decomposed the best-fitting Keplerian RV curve into Fourier components. For the best-fitting parameters $e=0.4241$, $K=17.299~{\rm km,s^{-1}}$, and $\omega=117.73^\circ$, the Fourier amplitudes for $n=1$--7 are approximately 14.46, 5.83, 2.65, 1.27, 0.63, 0.32, and 0.16~${\rm km,s^{-1}}$, respectively. The corresponding periods are 280.5, 140.3, 93.5, 70.1, 56.1, 46.8, and 40.1~d. The harmonic amplitudes decrease rapidly with increasing harmonic order, as expected from their dependence on eccentricity. In particular, the predicted amplitudes of the $n=2$--5 components are larger than the post-fit RV rms of approximately $0.29~{\rm km,s^{-1}}$, whereas the $n=6$ component is comparable to the residual scatter and higher-order components are progressively smaller. The present data set is therefore expected to be most sensitive to harmonics through approximately $n=5$, while the detectability of $n\gtrsim6$ becomes increasingly dependent on the temporal sampling and residual noise. The observed signals at 140.2, 93.5, and 70.8~d correspond to the $n=2$, 3, and 4 orbital harmonics, respectively.

Consistent with this interpretation, the 140.2, 93.5, and
70.8 d peaks fall below the adopted 1\% FAP threshold after
subtraction of the complete eccentric Keplerian model,
indicating that they represent the harmonic structure of the
binary RV curve rather than independent periodic signals.

The same harmonic sequence is also detected in the BVS, BVC,
line depths, H$_\alpha$ and H$_\beta$ equivalent widths, and
other spectroscopic diagnostics, although the significance
varies among the individual indicators. This behavior is
consistent with orbital-phase-dependent spectral blending, in
which the changing RV separation of the two stellar
components modifies the measured line profiles. The effect is
expected to be more pronounced when the diagnostics are
measured over fixed wavelength intervals.

Intrinsic stellar variability is not favored as the dominant
origin of the detected periodicities. The absence of
Ca\,II H core emission agrees with previous studies
indicating weak chromospheric activity
\citep{Pace2013,Seach2020,2023MNRAS.522..792M}. Although a
weak magnetic field has been detected on $\chi$~Dra~A, it is
unlikely to reproduce the observed harmonic sequence.
Likewise, rotational modulation is disfavored because the
estimated rotation period of approximately 23~d
\citep{2018MNRAS.473L..41L} is substantially shorter than the
detected 70--280~d periodicities. The ASAS-SN periodogram
contains power near 140-d, but this feature is not regarded
as an independent detection because it may be affected by
seasonal sampling and data normalization.

An additional-companion interpretation is likewise
disfavored. The previously reported 12-d RV residual signal
\citep{2018MNRAS.473L..41L} is not recovered in the extended
data set, and the representative binary-plus-planet 
configuration for the 140-d signal becomes dynamically
unstable within approximately two years. Although this
calculation does not establish a general stability limit, it
provides no support for a planetary interpretation of the
140-d signal.

Taken together, these results strongly suggest that the
140.2, 93.5, and 70.8-d periodicities represent Fourier
harmonics of the eccentric 280.5-d binary orbit, while the
same harmonic pattern is imprinted on spectroscopic
diagnostics through orbital-phase-dependent spectral
blending. Consequently, additional periodicities detected in
eccentric SB2 systems should be interpreted only after
modeling the complete binary orbit and evaluating the effects
of phase-dependent spectral blending. Where possible,
spectroscopic diagnostics should be measured from
disentangled component spectra or obtained at orbital phases
where line blending is minimized
\citep{Simon1994,Hadrava1995}.

These findings emphasize that harmonic signatures generated
by eccentric binary orbits can propagate into a wide range of
spectroscopic diagnostics through phase-dependent spectral
blending, highlighting the need to account for both orbital
harmonics and blending effects before attributing additional
periodicities in eccentric SB2 systems to stellar activity or
additional companions.

\acknowledgments
BCL acknowledges partial support by the KASI (Korea Astronomy and Space Science Institute) grant 2026-1-904-01.
GV and GG were supported by the Russian Science Foundation (RSF), project no. 25-1200003. 
MGP was supported by the Basic Science Research Program through the NRF funded by the Ministry of Education (RS-2019-NR045193, RS-2018-NR031074) and KASI under the R\&D program supervised by the Ministry of Science, ICT and Future Planning.
BL acknowledges support by the NRF grant funded by MSIT (Grant No. RS-2022-NR072247).
SHG acknowledges support by the National Natural Science Foundation of China (NSFC) (grants Nos. 10373023, 10773027 and U1531121), support by the Yunnan Fundamental Research Project (grant No. 202305AS350009), and the science research grant from the China Manned Space Project.
HYC was supported by Basic Science Research Program through the National Research Foundation of Korea (NRF) funded by the Ministry of Education (RS-2018-NR031074).


\bibliography{jkas-ref}


\begin{appendix} 
\section{RV measurements}
We list the Julian date (JD), radial velocity (RV), and corresponding
measurement uncertainty ($\sigma$) for each observation.

\begin{table*}
\renewcommand{\thetable}{\arabic{table}}
\centering
\caption{Relative RV measurements for $\chi$ Draconis from March 2017 to May 2026 using the BOES.} \label{tab3}
\begin{tabular}{ccccccccc}
\hline
\hline
JD & RV  & $\pm \sigma$ & JD & RV  & $\pm \sigma$  & JD & RV  & $\pm \sigma$\\
$-$2,400,000 &{m\,s$^{-1}$}& {m\,s$^{-1}$}& $-$2,400,000 & {m\,s$^{-1}$} & {m\,s$^{-1}$} & $-$2,400,000 & {m\,s$^{-1}$} & {m\,s$^{-1}$}\\
\hline
57819.196309  & -16902.4   &    19.6  &   58379.937343 &  -17057.9   &    45.7  &    59149.960298 &   15211.3  &     72.3   \\     
57819.207860  & -16920.8   &    15.0  &   58380.008779 &  -16950.9   &    24.4  &    59150.946324 &   15141.1  &     71.7   \\     
57819.275289  & -16917.6   &    13.3  &   58384.160745 &  -16082.9   &    21.8  &    59151.965822 &   14989.0  &     74.8   \\     
57822.176345  & -16311.8   &    19.1  &   58386.131680 &  -15627.3   &    24.7  &    59151.972083 &   14972.6  &     67.7   \\     
57822.246182  & -16308.8   &    22.1  &   58388.002476 &  -15138.3   &    30.1  &    59160.955693 &   12743.9  &     87.9   \\     
57822.302327  & -16276.7   &    16.9  &   58392.048282 &  -13996.8   &    38.3  &    59160.960717 &   12765.4  &     90.9    \\    
57822.365128  & -16278.8   &    21.5  &   58394.084055 &  -13441.5   &    46.7  &    59161.963187 &   12363.6  &     73.7    \\    
57846.117939  &  -9671.6   &    55.1  &   58395.041264 &  -13125.0   &    42.8  &    59161.967065 &   12357.8  &     81.5    \\    
57846.348828  &  -9664.7   &    54.9  &   58414.961723 &   -7663.8   &    47.2  &    59227.877246 &  -15626.2  &     31.4    \\    
57847.191690  &  -9395.4   &    56.4  &   58415.923467 &   -7303.8   &    54.2  &    59228.877239 &  -15374.7  &     32.0    \\    
57847.350578  &  -9340.0   &    38.2  &   58421.904923 &   -5929.9   &    62.4  &    59230.877225 &  -14823.0  &     29.1    \\    
57851.147531  &  -8436.0   &    56.7  &   58422.883101 &   -5688.6   &    60.6  &    59231.877218 &  -14570.9  &     37.1    \\    
57856.064766  &  -7091.1   &    57.2  &   58450.877970 &    1016.3   &    54.6  &    59296.251560 &    1457.2  &     60.5    \\    
57856.067764  &  -7105.0   &    53.9  &   58472.881286 &    3506.0   &    78.1  &    59297.167870 &    1650.8  &     62.6    \\    
57856.177161  &  -7069.5   &    51.3  &   58475.892018 &    3971.6   &    63.1  &    59298.209873 &    1718.6  &     57.9    \\    
57856.179533  &  -7069.7   &    55.7  &   58519.326045 &   11157.9   &    67.0  &    59299.168543 &    1831.8  &     74.2    \\    
57856.298421  &  -7046.9   &    57.2  &   58532.276179 &   12679.5   &    61.4  &    59300.126866 &    1952.8  &     68.2    \\    
57856.300609  &  -7068.2   &    51.0  &   58562.173556 &   15559.7   &    61.2  &    59311.209046 &    3113.2  &     61.4    \\    
57857.113507  &  -6878.2   &    62.7  &   58577.140100 &   15991.9   &    59.4  &    59330.084579 &    6161.4  &    101.3    \\    
57857.254778  &  -6791.4   &    58.9  &   58578.171606 &   15942.6   &    68.8  &    59330.086315 &    6259.7  &     81.2     \\   
57859.171776  &  -6302.6   &    44.1  &   58605.046973 &   10587.0   &    92.4  &    59359.001100 &   10823.3  &     98.2     \\   
57893.100524  &   1480.3   &    62.1  &   58606.112487 &   10028.5   &    67.9  &    59359.209433 &   10815.0  &     99.3     \\   
57893.302329  &   1566.3   &    60.2  &   58619.238517 &     868.1   &    76.7  &    59359.959431 &   10974.5  &    107.2     \\   
57895.061814  &   1749.3   &    49.1  &   58620.125828 &     -17.3   &    56.6  &    59370.001083 &   12338.2  &     77.0     \\   
57895.295540  &   1765.1   &    46.4  &   58625.018403 &   -5649.6   &    52.2  &    59370.209417 &   12404.3  &     77.5     \\   
57896.112679  &   1828.9   &    49.5  &   58626.039893 &   -6728.4   &    58.8  &    59371.001083 &   12434.4  &     87.2     \\   
57896.295966  &   1869.7   &    45.0  &   58627.147448 &   -7745.1   &    76.5  &    59550.919039 &   -4311.5  &     64.9     \\   
57899.000577  &   2075.2   &    62.4  &   58743.085873 &    2334.6   &    49.4  &    59571.877351 &     777.1  &     71.8     \\   
57900.279289  &   2228.2   &    57.7  &   58743.979645 &    2457.7   &    43.2  &    59634.213667 &   10062.7  &    115.3     \\   
57900.990943  &   2287.8   &    55.5  &   58772.980528 &    7110.1   &    72.4  &    59635.213656 &   10237.3  &     64.2     \\   
57901.287597  &   2370.3   &    54.8  &   58772.983502 &    6951.7   &    74.1  &    59635.257059 &   10190.8  &     94.5     \\   
57901.990709  &   2441.7   &    65.7  &   58863.312879 &   15740.5   &    61.1  &    60032.250804 &  -10087.2  &     69.2     \\   
57902.276936  &   2461.0   &    59.4  &   58898.300627 &    1810.4   &    66.2  &    60033.167461 &  -10900.2  &     60.2     \\   
57907.085784  &   2931.6   &    69.8  &   58898.304527 &    1834.9   &    56.0  &    60033.167461 &  -10920.0  &     66.5      \\  
57909.997958  &   3314.3   &    71.4  &   58943.237592 &  -16566.0   &    15.2  &    60036.292429 &  -13562.3  &     52.0      \\  
57910.023780  &   3274.5   &    64.9  &   58943.241527 &  -16559.7   &    15.1  &    60036.293124 &  -13507.9  &     51.2      \\  
57910.126453  &   3328.4   &    68.1  &   58944.279538 &  -16311.4   &    20.1  &    60104.166704 &   -6210.7  &     94.4      \\  
57912.984810  &   3671.7   &    70.9  &   58944.285406 &  -16325.5   &    21.0  &    60448.042088 &    5594.8  &    116.6      \\  
57914.143468  &   3821.1   &    74.0  &   58945.203348 &  -16138.0   &    21.8  &    60448.042783 &    5608.0  &     83.1      \\  
57915.966895  &   4191.4   &    71.5  &   58969.107640 &   -9465.5   &    51.5  &    60449.209445 &    5838.9  &     71.0      \\  
57933.983223  &   7520.3   &    70.7  &   58970.184728 &   -9135.1   &    49.1  &    60449.209445 &    5812.2  &    106.6      \\  
57934.178814  &   7571.7   &    72.1  &   59007.016720 &     -92.8   &    81.7  &    60450.084442 &    6046.7  &     95.1      \\  
58014.955539  &  16077.4   &    64.1  &   59007.992137 &     205.3   &    52.2  &    60721.335978 &    4003.8  &     79.6      \\  
58014.975586  &  16044.1   &    62.3  &   59008.980679 &     406.8   &    65.7  &    60760.210551 &   10621.1  &    105.3     \\   
58016.938952  &  16063.1   &    78.2  &   59009.992068 &     603.8   &    53.4  &    60823.002129 &   15978.7  &     74.8     \\   
58018.945166  &  16023.4   &    52.7  &   59127.990200 &   15885.5   &    65.3  &    61008.920766 &    5636.9  &     77.6     \\   
58047.945886  &   8256.2   &    55.9  &   59128.906366 &   15857.5   &    66.0  &    61155.210623 &  -10696.7  &     47.1     \\   
58051.978858  &   4816.9   &    64.0  &   59133.021845 &   16049.0   &    85.4  &    61170.209833 &  -18188.4  &     30.1     \\   
58288.064834  &  15907.7   &    78.7  &   59149.021148 &   15367.5   &    77.0  &                 &            &              \\   
58367.093070  & -18326.4   &    30.8  &   59149.955669 &   15245.8   &    72.1  &                 &            &              \\   
                                                                                                              
\hline
\end{tabular}
\end{table*}

\begin{table*}
\renewcommand{\thetable}{\arabic{table}}
\centering
\caption{RV measurements for $\chi$ Draconis from February 2023 to June 2026 using the NRES.} \label{tab4}
\begin{tabular}{lccclccc}
\hline
\hline
BJD & RV  & $\pm \sigma$ & site  &  BJD & RV  & $\pm \sigma$ & site\\
$-$2,400,000 &{km\,s$^{-1}$}& {km\,s$^{-1}$} &   & $-$2,400,000 &{km\,s$^{-1}$}& {km\,s$^{-1}$} &   \\
\hline
59999.99650	 &   43.834	 &   0.047  &  	McDonald  &  60574.29174	 &   37.559	 &   0.061  &  	Wise       \\
60102.92146	 &   23.889	 &   0.044  &  	McDonald  &  60574.29385	 &   37.596	 &   0.056  &  	Wise       \\
60102.92359	 &   23.903	 &   0.052  &  	McDonald  &  60575.19641	 &   36.886	 &   0.057  &  	Wise       \\
60105.85027	 &   24.763	 &   0.040  &  	McDonald  &  60575.19852	 &   36.919	 &   0.049  &  	Wise       \\
60105.85240	 &   24.716	 &   0.050  &  	McDonald  &  60606.57352	 &   12.413	 &   0.041  &  	McDonald   \\
60122.77552	 &   28.632	 &   0.033  &  	McDonald  &  60606.57564	 &   12.418	 &   0.041  &  	McDonald   \\
60122.77765	 &   28.642	 &   0.027  &  	McDonald  &  60626.55823	 &   13.815	 &   0.043  &  	McDonald   \\
60153.62371	 &   33.721	 &   0.063  &  	McDonald  &  60626.55612	 &   13.830	 &   0.048  &  	McDonald   \\
60153.62585	 &   33.709	 &   0.065  &  	McDonald  &  60711.02744	 &   33.303	 &   0.053  &  	McDonald   \\
60154.62304	 &   33.821	 &   0.056  &  	McDonald  &  60746.95438	 &   39.170	 &   0.042  &  	McDonald   \\
60154.62516	 &   33.849	 &   0.051  &  	McDonald  &  60746.95718	 &   39.168	 &   0.041  &  	McDonald   \\
60155.62260	 &   33.983	 &   0.050  &  	McDonald  &  60762.84812	 &   41.363	 &   0.040  &  	McDonald   \\
60155.62472	 &   33.995	 &   0.045  &  	McDonald  &  60762.85087	 &   41.341  &   0.044  &  	McDonald   \\
60250.16596	 &   46.182	 &   0.051  &  	Wise      &  60818.69574	 &   46.387	 &   0.030  &  	McDonald   \\
60550.29225	 &   45.870	 &   0.059  &  	Wise      &  60818.69848	 &   46.396	 &   0.031  &  	McDonald   \\
60550.29436	 &   45.822	 &   0.063  &  	Wise      &  60890.85220	 &   11.767	 &   0.046  &  	McDonald   \\
60551.28536	 &   45.717	 &   0.059  &  	Wise      &  60890.85494	 &   11.737	 &   0.049  &  	McDonald   \\
60551.28747	 &   45.756	 &   0.060  &  	Wise      &  60938.21143	 &   22.347	 &   0.080  &  	Wise       \\
60552.22318	 &   45.651	 &   0.060  &  	Wise      &  60938.21507	 &   22.313  &   0.076  &  	Wise       \\
60552.22529	 &   45.688	 &   0.061  &  	Wise      &  61216.34013	 &   21.687	 &   0.085  &  	Wise       \\
60574.19836	 &   37.656	 &   0.062  &  	Wise      &  61216.34378	 &   21.704	 &   0.081  &  	Wise       \\
60574.20047	 &   37.657	 &   0.060  &  	Wise      &               &           &          &       \\

\hline
\end{tabular}
\end{table*}

\end{appendix}

\end{document}